\documentclass[]{furthersea}

\setcitestyle{super,open={},close={},citesep={,}}
\makeatletter\def\NAT@sort{\@ne}\def\NAT@cmprs{\@ne}\makeatother

\title{Training on sampled conformations brings learned Poisson--Boltzmann solvation to molecular dynamics}

\author{Yongxian Wu}
\author[*]{Junhao Liu}

\affiliation{University of California, Irvine}
\contribution[*]{Corresponding author}

\abstract{Solving the Poisson--Boltzmann (PB) equation at every step of molecular dynamics is too costly, so implicit-solvent simulations typically use generalized Born (GB) approximations. Learned models predict PB energies of single structures, but dynamics depends on energy differences between conformations and on forces. Agreement on single structures is not enough: models trained on them were not closer to PB than GB in conformational energy differences on any of 14 test peptides and proteins. DynaPB instead anchors a learned correction on GB and trains it on PB solutions for protein structures and GB-sampled conformations. On the same systems, none seen in training, it was closer to PB than each of 11 GB variants in conformational energy differences and forces, conserved energy in short simulations and, on a GPU, was a median of 417 times faster per evaluation than serial PB on one CPU core.}

\date{\today}
\correspondence{Junhao Liu at \email{junhao.liu@uci.edu}}
\metadata[Code]{\url{https://github.com/yxwu21/dynapb}}

\begin{document}

\maketitle

\section{Introduction}
Implicit-solvent models describe the effect of water on a biomolecule without simulating water molecules, which lowers
the cost of computing solvation energies and of running molecular dynamics (MD) of proteins\cite{Roux1999Implicit}.
Most of them describe the polar, electrostatic part of solvation either with the Poisson--Boltzmann (PB) equation,
solved numerically on a grid\cite{Luo2002PB,Wang2010PBSolvers}, or with generalized Born (GB) models, which approximate
PB analytically and are much faster\cite{Still1990GB,Hawkins1996HCT,Onufriev2004OBC}.
GB models are commonly parameterized against PB; the parameters of the GBn and GBn2 models, for example, were fitted to
PB\cite{Mongan2007GBn,Nguyen2013GBneck2}.

\begin{figure}[!tp]
\centering
\includegraphics[width=\textwidth]{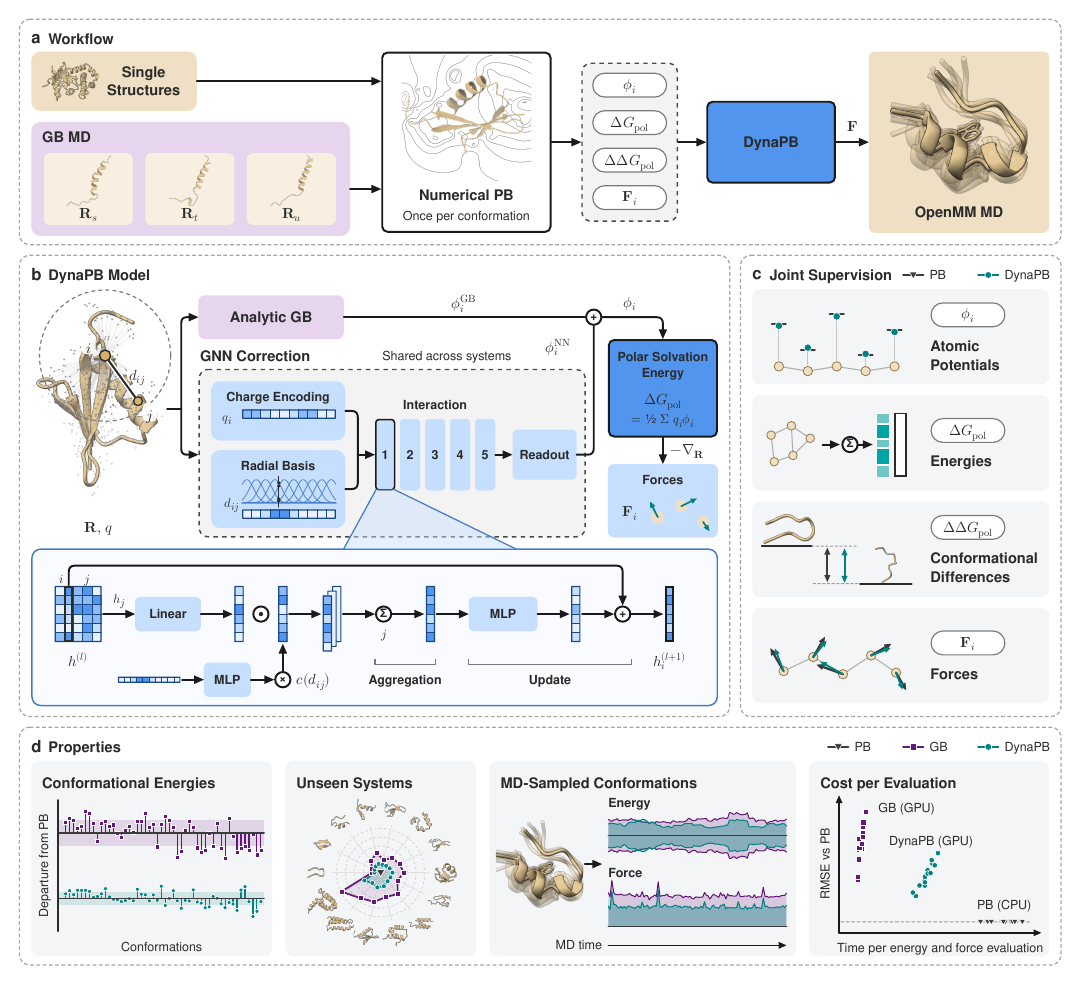}
\caption{DynaPB adds a shared graph neural network correction to analytic generalized Born and is trained once on numerical Poisson--Boltzmann labels. (a) Single protein structures and conformations sampled by GB molecular dynamics are labeled once with numerical PB, and the trained model supplies polar solvation forces to MD in OpenMM. (b) Each atomic reaction-field potential is the analytic GB potential plus a GNN correction shared across systems, computed from charges and interatomic distances within 15~\AA; the potentials give the polar solvation energy, whose negative gradient gives the forces. Below, one of the five GNN interaction blocks. (c) Training fits four PB quantities jointly: atomic potentials, energies, energy differences between conformations of one molecule and forces. (d) DynaPB and GB compared with PB: centered energies of 50 NTL9 conformations, conformational RMSE on the 14 unseen test systems, energies and forces along a 500~ps DynaPB trajectory of Trp-cage, and cost per energy and force evaluation.}\label{fig1}
\end{figure}

In MD, PB would have to be solved again at every integration step, which makes it too costly for routine
use\cite{Lu2003PBDynamics,Liao2024SolvationForce}. GPU solvers accelerate single PB
calculations\cite{Wu2026AmberTorchPB}, but in Amber, MD with numerical PB runs on CPUs in the sander
program\cite{Amber2026Manual}.
Implicit-solvent MD of proteins therefore typically samples the GB approximation rather than the PB model it
approximates, and it inherits GB's departures from PB in the energy differences between conformations and in the forces.
Such departures can matter for the conformations sampled. For the alanine decapeptide with the ff99SB force field,
differences in polar solvation free energy between conformations computed with the Poisson equation were closer to those
of TIP3P explicit solvent than those of the GB models tested, and replica-exchange MD gave helix contents of 24.6\% with
the HCT and 10.1\% with the OBC GB models, against 2.45\% in TIP3P and 1.37\% with GBn\cite{Roe2007Secondary}.
To bring routine MD closer to PB, a model would have to apply to new proteins without new PB calculations, and its forces
would have to conserve energy when integrated.

Machine learning offers another route to PB-like solvation at lower cost. Learned PB models predict the polar solvation
energies of biomolecules from their structures and have been trained and assessed mainly on the energies of individual
structures\cite{Chen2024PBML,Wu2025PBGNN,Wu2024PBNeF}; one such model has supplied the solvation energy at every step of
implicit-solvent Monte Carlo\cite{Chen2021MLIMC}.
MD, however, depends on how the solvation energy changes between conformations of the same molecule and on its gradient,
the forces. Agreement with PB on individual structures does not by itself constrain these quantities: as shown below,
models trained on single structures, including PBGNN, departed further from PB than GB in the energy differences between
conformations.

Learned solvation models that have been used in MD differ in what they learn and from which reference. A network trained
for one small molecule at a time on PB energies and forces has driven enhanced-sampling MD, with the forces predicted as
an output separate from the energy\cite{Liao2024SolvationForce}. Transferable networks have been trained on GBn2
solvation free energies of proteins\cite{Airas2025Schake}, on explicit-solvent simulations of
peptides\cite{Katzberger2023GBGNN} and on effective energies distilled from a protein language
model\cite{Airas2026ESMDistill}, and system-specific networks have learned explicit-solvent
effects\cite{Chen2021ISSNet,Coste2024IonicMedia}, in one case as a correction to a PB prior\cite{Slejko2026DISPB}.
None of these targets the PB energy differences between conformations and the PB forces of proteins outside the training
data, so it has not been tested whether a transferable model with forces derived from its energy can approach PB in both
and drive stable MD. We take numerical PB as the reference because it is the continuum model that GB approximates and
against which GB models are commonly parameterized.

Here we ask whether PB solutions computed once, for single protein structures and for conformations sampled by GB
dynamics, can train a transferable model with energy-derived forces that is closer to PB than GB in conformational energy
differences and forces on peptides and proteins outside its training data, including on the conformations visited by its
own dynamics.
Our model, DynaPB, keeps an analytical GB potential and adds a graph neural network correction whose parameters are
shared across molecules (Fig.~\ref{fig1}(a,b)).
Because the GB formula departs from the Poisson solution even when its effective Born radii are
exact\cite{Onufriev2011GrossErrors}, the network corrects the atomic reaction-field potentials rather than the GB
parameters.
DynaPB is trained jointly on PB atomic potentials, solvation energies, energy differences between conformations and
forces (Fig.~\ref{fig1}(c)); its forces are the negative gradient of its energy, and as an OpenMM
force\cite{Eastman2024OpenMM8} it supplies polar solvation forces to MD on GPUs for new peptides and proteins without
further PB calculations or retraining.

Across 14 peptides and proteins of 166 to 1,352 atoms that were not in the training data, DynaPB's conformational energy
differences and forces were closer to PB than those of each of 11 GB variants on every system, with median
conformational RMSEs of 2.95 and 5.75~kcal/mol for DynaPB and the best GB variant of each system, and median force
RMSEs of 0.85 and 1.23~kcal/(mol\,\AA).
Models trained on single structures only, including PBGNN, were not closer to PB than GB on any system.
In MD, DynaPB conserved energy, and on the conformations visited by its own trajectories and by trajectories driven by
numerical PB forces, it remained closer to PB than the GB variants tested.
On a GPU, one evaluation of its energy and forces was a median of 417 times faster than serial PB on one CPU core and 147
times slower than GBn2 on the same GPU; on one CPU core, it took about as long as serial PB.
In the sequence of models leading to DynaPB, adding the GB baseline was the change after which a transferable model was
closer to PB than GB on every test system.
To our knowledge, DynaPB is the first transferable, learned PB potential with energy-derived forces whose conformational
energy differences and forces have been tested against numerical PB on proteins excluded from training.

\section{Results}\label{sec:results}

\subsection{A GB-anchored PB potential trained once on sampled conformations}

DynaPB is trained on numerical Poisson--Boltzmann (PB) solutions, computed once, to provide
polar solvation energies and forces for molecular dynamics without re-solving PB at every
integration step (Fig.~\ref{fig1}(a)). The training data combine single protein structures, which supply
variation in solvation across diverse folds, with conformations sampled by generalized Born (GB)
molecular dynamics, which supply variation within individual molecules. Each structure or
conformation is labeled once with numerical PB, yielding atomic reaction-field potentials, polar
solvation energies, within-molecule conformational energy differences, and atomic forces. In
total, 365 protein structures and conformations of 240 peptides and proteins are used for
training. After training, one set of parameters is shared across all molecules: applying DynaPB
to unseen peptides and proteins requires neither additional PB calculations nor retraining.

The atomic reaction-field potential in DynaPB is expressed as the sum of an analytical GB
potential and a graph neural network correction whose parameters are shared across all molecules
(Fig.~\ref{fig1}(b)). Because the analytical term already approximates the PB reaction field using the same
charges and radii, the network need only learn the residual departure of PB from GB rather than
the full solvation response. The network uses continuous-filter message
passing\cite{Schutt2018SchNet} to aggregate information from neighboring atoms within a cosine
cutoff at 15~\AA. Both the cutoff function and its first derivative vanish at this radius,
avoiding the energy discontinuities that a hard cutoff would introduce when atoms cross the
neighbor-list boundary. The polar solvation energy is obtained as a charge-weighted sum of the
atomic potentials, and its negative coordinate gradient, evaluated by automatic differentiation
through both the analytical and learned components, yields forces that are conservative by
construction. The trained model is exported as a TorchScript module and integrated into
OpenMM\cite{Eastman2024OpenMM8} through the TorchForce interface, where it supplies polar
solvation forces alongside a standard molecular mechanics force field on GPUs.

\begin{figure}[!tp]
\centering
\includegraphics[width=\textwidth]{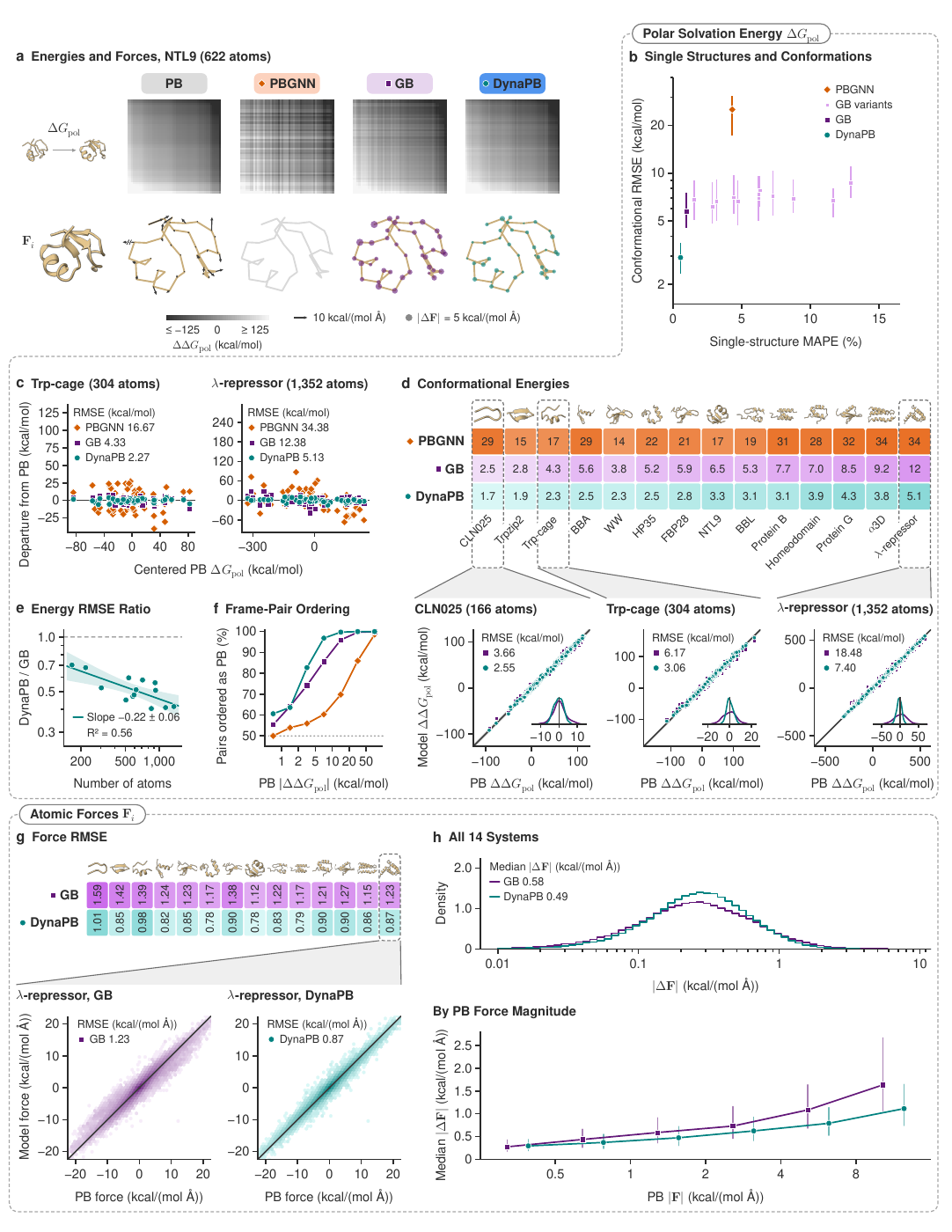}
\end{figure}
\begin{figure}[!tp]
\caption{DynaPB approximates PB conformational energies and forces more closely than GB, whereas PBGNN, trained on single structures, departs further from PB. GB is the best of 11 GB model and radius combinations for each system and quantity (for the single-structure error in (b), for each protein). (a) NTL9 (50 conformations): differences in polar solvation energy between conformations ($\Delta\Delta G_\mathrm{pol}$; conformations ordered by PB $\Delta G_\mathrm{pol}$, gray scale clipped at $\pm$125~kcal/mol) and, for one conformation at 300~K, the net PB force on each residue (arrows from C$\alpha$) and each model's departure from it (disk area proportional to $|\Delta\mathbf{F}|$); PBGNN forces are not shown. (b) Single-structure against conformational accuracy of PBGNN, each of the 11 GB variants, GB and DynaPB: mean absolute percentage error (MAPE) of the polar solvation energies of single structures of 106 test proteins against PB recomputed with the PB settings of this work, and the conformational RMSE on the 14 test systems (marker, median; bar, interquartile range). (c) Departures from PB for 50 conformations of Trp-cage and $\lambda$-repressor, two proteins outside the training data of PBGNN and DynaPB; energies are centered on their own means over the 50 conformations, and the keys give the conformational RMSE. (d) Conformational RMSE (kcal/mol) on the 14 test systems in order of size, and $\Delta\Delta G_\mathrm{pol}$ of 400 conformation pairs of CLN025, Trp-cage and $\lambda$-repressor against PB (insets, densities of the departures from PB; keys, RMSE). (e) Ratio of the DynaPB to the GB conformational RMSE against system size, with a least-squares fit of the log ratio on log atom count (slope $\pm$ standard error) and its 95\% confidence band. (f) Percentage of conformation pairs (17,150 in the 14 systems) whose energy order agrees with PB, in bins of PB $|\Delta\Delta G_\mathrm{pol}|$. (g) Force RMSE (kcal/(mol\,\AA)) on the 14 systems, and force components of $\lambda$-repressor (50 conformations $\times$ 1,352 atoms) against PB in hexagonal bins (log count). (h) Atomic force departures $|\Delta\mathbf{F}| = |\mathbf{F} - \mathbf{F}_\mathrm{PB}|$ pooled over the 14 systems (471,450 atom-conformations; keys, medians), and their median and interquartile range in bins of PB force magnitude.}\label{fig2}
\end{figure}

The model is trained jointly on four numerical PB quantities: atomic reaction-field potentials,
polar solvation energies, conformational energy differences, and forces (Fig.~\ref{fig1}(c)). The atomic
potentials provide a dense, per-atom training signal, while the total energies constrain
solvation across proteins of different sizes and folds. Critically, the conformational energy
differences measure the variation of polar solvation between configurations of the same molecule,
the quantity that molecular dynamics depends on, and are insensitive to any
conformation-independent offset. The force targets constrain the local gradient of the energy
surface; because the predicted forces are derivatives of the predicted energy, the force loss
directly shapes the energy landscape rather than training a separate output. This combination is
motivated by the observation that agreement with PB on single structures does not guarantee
agreement in conformational energy differences, as we demonstrate below.

We assessed DynaPB on 14 peptides and proteins not seen during training, spanning 166 to 1,352
atoms (Fig.~\ref{fig1}(d)). Compared with the best-performing GB variant for each system, DynaPB
approximates PB conformational solvation energies and forces more closely across all systems
tested. This advantage holds on conformations visited during molecular dynamics. One DynaPB
evaluation on a GPU takes less time than serial numerical PB on one CPU core.

\subsection{Models trained on single structures fall short of GB on conformational energy differences}

Molecular dynamics depends on the variation of polar solvation energy across conformations, not on
absolute energies of individual structures. We therefore assessed conformational accuracy on 50
conformations per test system, sampled by GB molecular dynamics at 300~K and 450~K (25 at each
temperature), from the differences in polar solvation energy between conformations
($\Delta\Delta G_\mathrm{pol}$; Fig.~\ref{fig2}(a)). Conformational RMSE, the root-mean-square difference
between model and PB energies after subtracting their respective per-system means, measures departures
from PB in these differences and is insensitive to any constant offset. For each system and each
quantity, models were compared with the best of 11 GB model and radius combinations, the best GB
variant (called GB below and in the figures; for single structures, the best for each protein;
Methods).
PBGNN\cite{Wu2025PBGNN} reproduced the polar solvation energies of single structures of 106 test
proteins, computed with the PB settings used throughout this work, with a mean absolute percentage
error (MAPE) of 4.31\% (Fig.~\ref{fig2}(b)), yet its median conformational RMSE on the 14 test systems
was 25.10~kcal/mol, exceeding GB on every system (GB median, 5.75~kcal/mol). A model with the same
network as DynaPB but without the analytical GB baseline, trained on single-structure data only
(Table~\ref{tab1}), achieved a single-structure MAPE of 2.90\% but a median conformational RMSE of
15.55~kcal/mol and did not outperform GB on any system.
The MAPEs of both models were lower than those of most of the 11 GB variants taken individually
(1.54\% to 12.93\%), whereas their median conformational RMSEs exceeded those of all 11 variants
(6.18 to 8.71~kcal/mol; Fig.~\ref{fig2}(b)). The discrepancy between single-structure and
conformational accuracy was not specific to PBGNN.

In NTL9 (622 atoms), with conformations ordered by PB energy, the $\Delta\Delta G_\mathrm{pol}$
matrices of GB and DynaPB largely follow the smooth gradient of the PB matrix, whereas the PBGNN
matrix is crossed by stripes, which mark conformations whose PBGNN energies fall out of PB order
(Fig.~\ref{fig2}(a)). Trp-cage (304 atoms) and $\lambda$-repressor (1,352 atoms, the largest test system) illustrate
this contrast (Fig.~\ref{fig2}(c)). Both systems are absent from the training data of PBGNN and
DynaPB. The conformational RMSEs, computed after removing each model's per-system mean energy,
were 16.67 and 34.38~kcal/mol for PBGNN, 4.33 and 12.38~kcal/mol for GB
(GBn2/mbondi2 and HCT/mbondi, respectively), and 2.27 and 5.13~kcal/mol for DynaPB. This
ordering (PBGNN furthest from PB, DynaPB closest) held across all 14 test systems (Fig.~\ref{fig2}(d) and
Supplementary Table~1). Of the models evaluated, DynaPB approximated the conformational
variation of PB polar solvation most closely.

\subsection{DynaPB is closer to PB than any tested GB variant in conformational energies and forces}

Across the 14 test systems (sequence identity to any training molecule at most 0.515; Methods), the
median conformational RMSE was 2.95~kcal/mol for DynaPB and 5.75~kcal/mol for the best GB variant,
and on every system DynaPB's RMSE was lower than that of each of the 11 GB variants
(Fig.~\ref{fig2}(d)). The ratio of DynaPB's RMSE to that of GB had a median of 0.51 and ranged from
0.40 (Protein~B) to 0.70 (CLN025). Energy differences between pairs of conformations show the same
contrast for CLN025 (166 atoms), Trp-cage (304 atoms) and $\lambda$-repressor (1,352 atoms): over 400
pairs of each system, the RMSE of $\Delta\Delta G_\mathrm{pol}$ from PB was 2.55, 3.06 and
7.40~kcal/mol for DynaPB, against 3.66, 6.17 and 18.48~kcal/mol for GB, and DynaPB's departures were
more narrowly distributed (Fig.~\ref{fig2}(d), insets). These pairwise RMSEs are larger than the
conformational RMSEs because each difference combines the departures of two conformations.

\begin{figure}[!tp]
\centering
\includegraphics[width=\textwidth]{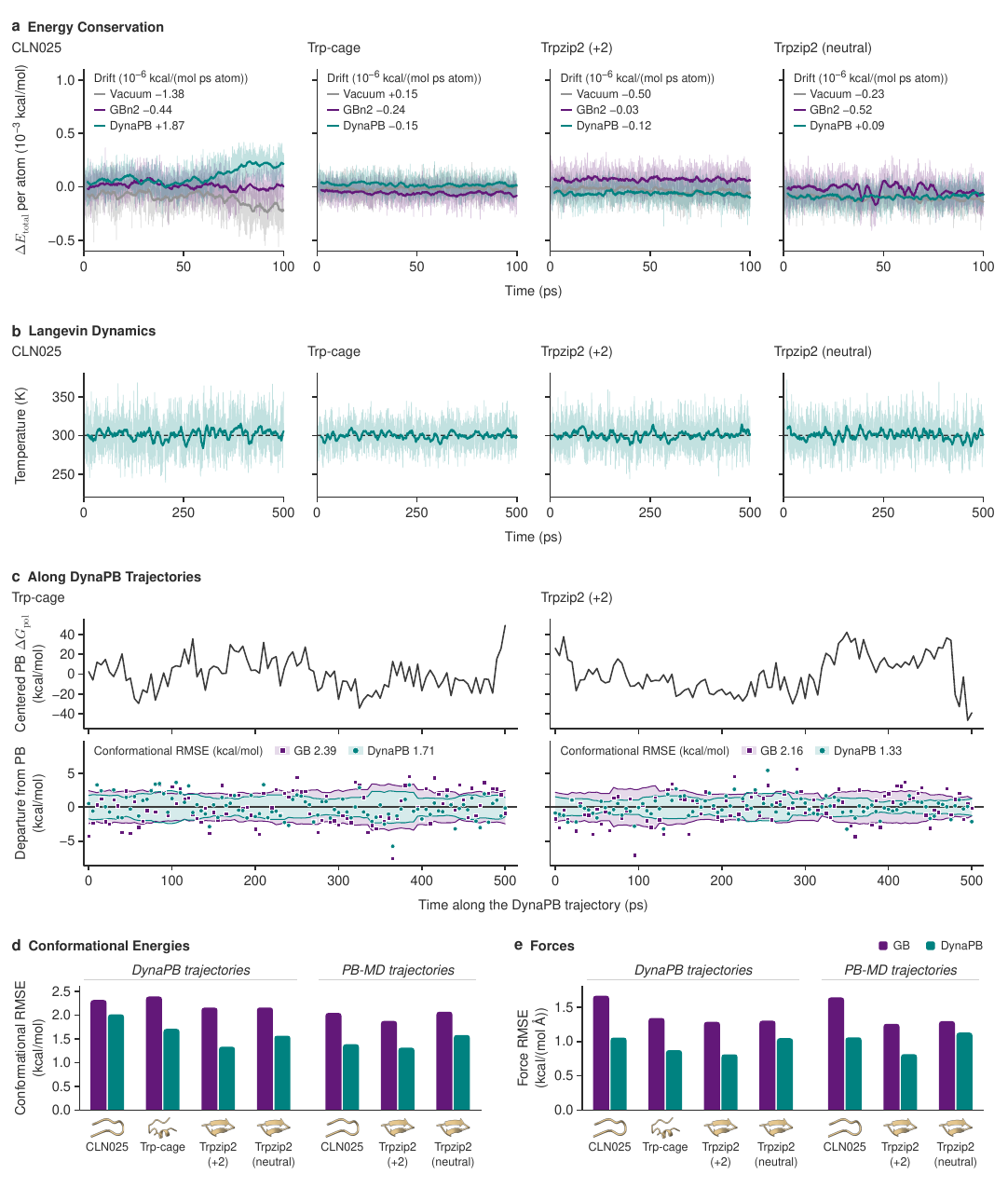}
\end{figure}
\begin{figure}[!tp]
\caption{DynaPB conserves energy in molecular dynamics and stays closer to PB than GB on conformations from DynaPB and PB molecular dynamics. In (c)--(e), conformations are labeled with numerical PB at a single grid placement, and GB is the best of four GB variants (HCT, OBC~I and OBC~II with mbondi radii, GBn2 with mbondi3 radii) for each trajectory and quantity. (a) Change in total energy per atom from its initial value, $\Delta E_\mathrm{total}$, during 100~ps NVE simulations (Verlet integrator, 0.25~fs time step) of CLN025, Trp-cage, Trpzip2 (+2) and Trpzip2 (neutral; both lysines uncharged) with ff14SB alone (Vacuum), ff14SB with OpenMM GBn2 (GBn2) and ff14SB with DynaPB; faint lines, values every 0.025~ps; bold lines, 2~ps running means; keys, drift from a linear fit to the unsmoothed energies. (b) Temperature during 500~ps simulations with ff14SB and DynaPB (Langevin dynamics at 300~K, 1~fs time step, friction 1~ps$^{-1}$); faint lines, values every 0.1~ps; bold lines, 10~ps running means; dashed lines, 300~K. (c) For 101 conformations saved every 5~ps along the Trp-cage and Trpzip2 (+2) trajectories of (b), PB $\Delta G_\mathrm{pol}$ centered on its mean (top) and the departures of GB and DynaPB from PB, each energy centered on its own mean (bottom); envelopes, plus and minus the running RMS of the departures over 11 conformations (50~ps); keys, conformational RMSE. (d) Conformational RMSE of GB and DynaPB on the four DynaPB trajectories (101 conformations over 500~ps) and on three trajectories driven by numerical PB forces (PB-MD; 100 conformations over 100~ps). (e) Force RMSE on the same seven trajectories; 11 of the 152,108 atomic forces, at which the PB and GBn2/mbondi3 forces differ by more than 30~kcal/(mol\,\AA), are excluded for every model.}\label{fig3}
\end{figure}

The ratio decreased with system size (Fig.~\ref{fig2}(e)). From the smallest to the largest system, the
conformational RMSE of GB rose from 2.49 to 12.38~kcal/mol and that of DynaPB from 1.75 to
5.13~kcal/mol. A least-squares fit of the log ratio on the log atom count gave a slope of
$-0.22 \pm 0.06$ (standard error; $R^2 = 0.56$, $P = 0.002$, $n = 14$) over the tested range of 166
to 1,352 atoms. DynaPB also ordered more pairs of conformations as PB did (Fig.~\ref{fig2}(f)). Of the
17,150 pairs within the 14 systems, those whose PB energies differed by 2 to 5 and by 5 to
10~kcal/mol were ordered as in PB for 82.7\% and 96.9\% of pairs by DynaPB, 74.2\% and 85.6\% by
GB, and 56.0\% and 60.3\% by PBGNN. For PB differences below 2~kcal/mol, the three models ordered
50\% to 64\% of pairs as in PB, where 50\% corresponds to chance; above 10~kcal/mol, a range that
holds 90\% of the pairs, DynaPB and GB ordered at least 96\% as in PB. These pooled pair statistics
describe the sampled conformations; pairs that share a conformation are not independent observations.

Force RMSE, the root-mean-square departure of the atomic force vectors from PB over all atoms and
conformations of a system, gave the same result (Fig.~\ref{fig2}(g)). With GB selected separately for
forces, DynaPB's force RMSE was lower on every system; the medians were 0.85~kcal/(mol\,\AA) for
DynaPB and 1.23~kcal/(mol\,\AA) for GB, and the per-system ratio had a median of 0.68 (range, 0.60
to 0.75; Supplementary Table~2). For $\lambda$-repressor, the force components of
DynaPB lay closer to the PB values than those of GB (GBn2/mbondi2), with force RMSEs of 0.87 and
1.23~kcal/(mol\,\AA). Pooled over all atoms of the 700 test conformations (471,450 atomic forces),
the median magnitude of the force departure from PB, $|\Delta\mathbf{F}|$, was
0.49~kcal/(mol\,\AA) for DynaPB and 0.58~kcal/(mol\,\AA) for GB (Fig.~\ref{fig2}(h)). The difference
grew with the magnitude of the PB force: for atoms whose PB force was below 0.5~kcal/(mol\,\AA), the
median $|\Delta\mathbf{F}|$ was 0.30~kcal/(mol\,\AA) for DynaPB and 0.28~kcal/(mol\,\AA) for GB,
whereas for PB forces of 4 to 8 and above 8~kcal/(mol\,\AA), it was 0.79 and 1.11~kcal/(mol\,\AA)
for DynaPB and 1.09 and 1.63~kcal/(mol\,\AA) for GB. Because DynaPB's forces are the negative
gradient of its energy, a single energy function was closer to PB than any tested GB variant on
every test system, in both conformational energy differences and atomic forces.

\subsection{Molecular dynamics driven by DynaPB}

The conformations used for training and testing were sampled by GB molecular dynamics. When DynaPB
drives the dynamics instead, two further properties are needed: integrating its forces must conserve
the total energy, and its agreement with PB must hold on the conformations that its own trajectories
visit, which can differ from those sampled by GB.
We ran molecular dynamics of CLN025, Trp-cage and Trpzip2, three of the 14 test systems, and of a
neutral form of Trpzip2 with both lysines uncharged (166 to 304 atoms), using the ff14SB force
field\cite{Maier2015ff14SB} with DynaPB in OpenMM\cite{Eastman2024OpenMM8}.
DynaPB was evaluated at every integration step, and its forces were passed from PyTorch to OpenMM as
an external force (Methods); the TorchForce module described above, tested separately, agreed with
this implementation to within a relative energy difference of $2.2\times10^{-5}$ (Supplementary
Table~3).
In 100~ps simulations at constant energy (NVE) with a 0.25~fs time step, the drift of the total
energy, from a linear fit over each trajectory, ranged from $-0.15$ to $+1.87$ with ff14SB and DynaPB,
against $-1.38$ to $+0.15$ with ff14SB alone and $-0.52$ to $-0.03$ with ff14SB and GBn2 (in
$10^{-6}$~kcal/(mol\,ps\,atom); Fig.~\ref{fig3}(a)).
In 500~ps Langevin simulations at 300~K with a 1~fs time step, all four trajectories ran the full
500~ps without triggering the checks for non-finite coordinates, bond-length deviations above
0.3~\AA{} or temperatures above 450~K (Methods), with mean temperatures of 299.8 to 301.6~K
(Fig.~\ref{fig3}(b)).

\begin{figure}[!tp]
\centering
\includegraphics[width=\textwidth]{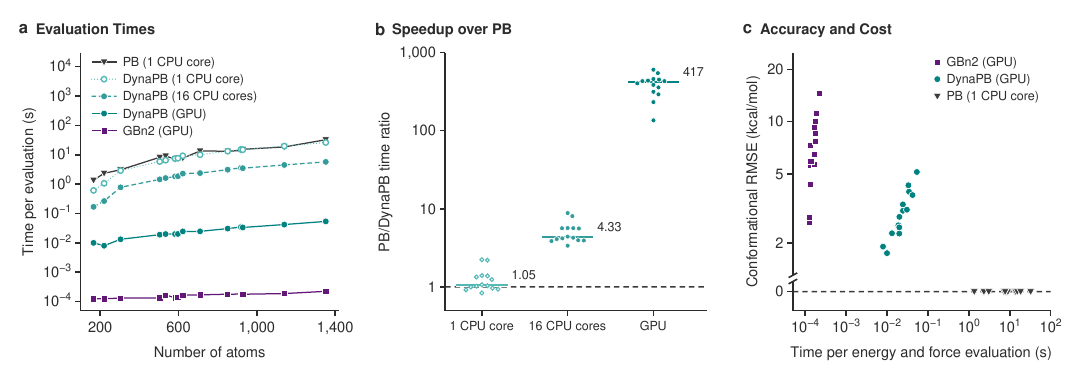}
\caption{On a GPU, one DynaPB evaluation takes less time than serial numerical PB and more than GBn2, and DynaPB's conformational energies are closer to PB than those of GBn2. Times are for one evaluation of the polar solvation energy and forces for the first conformation of each of the 14 test systems: PB with sander on one core of an AMD EPYC 9554 processor, using the settings of the PB-MD simulations in Fig.~\ref{fig3}; DynaPB on 1 or 16 physical cores of the same processor (one thread per core) or on one NVIDIA H100 NVL GPU (TF32 disabled); and GBn2 in OpenMM (mbondi3 radii) on the same GPU. CPU times are medians over four batches, each giving the median of 20 timed DynaPB evaluations or one PB step estimated from runs of three steps and one step; GPU times are medians of 20 (DynaPB) and 100 (GBn2) evaluations in one batch. DynaPB times include neighbor lists and transfers between CPU and GPU memory; DynaPB and GBn2 times exclude the molecular mechanics terms, and no time includes integration. (a) Time per evaluation against the number of atoms; lines join the systems in order of size. (b) Ratio of the PB time to the DynaPB time on 1 CPU core, 16 CPU cores and the GPU; dots, the 14 systems; bars and values, medians; dashed line, equal cost. (c) Conformational RMSE from PB (as in Fig.~\ref{fig2}(d)) of GBn2 and DynaPB against their time per evaluation on the GPU, one marker per system; PB, the reference, is drawn at zero (dashed line, below the axis break) at its time on one CPU core.}\label{fig4}
\end{figure}

To compare with PB along these trajectories, we labeled 101 conformations saved every 5~ps from each
Langevin trajectory with numerical PB and with GB.
Here the best GB variant was chosen for each trajectory and quantity from four variants evaluated on
these conformations, HCT, OBC~I and OBC~II with mbondi radii and GBn2 with mbondi3 radii (Methods),
rather than from the 11 variants used for the test systems; it is called GB below and in
Fig.~\ref{fig3}.
Along the Trp-cage and Trpzip2 (+2) trajectories, PB $\Delta G_\mathrm{pol}$ varied with standard
deviations of 15.8 and 19.0~kcal/mol, and the conformational RMSE was 1.71 and 1.33~kcal/mol for
DynaPB and 2.39 and 2.16~kcal/mol for GB (HCT/mbondi and OBC~I/mbondi, respectively;
Fig.~\ref{fig3}(c)).
The running RMS of the departures over 50~ps windows was lower for DynaPB than for GB at 92 and 94 of
the 101 conformations.

We extended the comparison to all four DynaPB trajectories and to three 100~ps trajectories of CLN025
and both forms of Trpzip2 driven by numerical PB forces (PB-MD; 100 conformations each), which sample
conformations independently of DynaPB (Fig.~\ref{fig3}(d,e)).
On the DynaPB trajectories, the conformational RMSE was 1.33 to 2.01~kcal/mol for DynaPB and 2.16 to
2.39~kcal/mol for GB, and the force RMSE was 0.81 to 1.06 and 1.29 to 1.67~kcal/(mol\,\AA); on the
PB-MD trajectories, the corresponding values were 1.31 to 1.58 and 1.88 to 2.07~kcal/mol, and 0.82 to
1.13 and 1.26 to 1.64~kcal/(mol\,\AA) (Supplementary Table~4).
Force RMSEs exclude 11 of the 152,108 atomic forces of the seven trajectories, at which the
single-placement PB labels showed isolated spikes; the same forces were excluded for every model
(Methods).
On each of the seven trajectories, DynaPB's RMSE was lower than that of GB for both quantities, with
DynaPB/GB ratios of 0.62 to 0.87 for energies and 0.63 to 0.87 for forces.
Thus, DynaPB conserved energy in NVE simulations, and on the conformations visited by its own
trajectories and by PB-MD, its conformational energy differences and forces stayed closer to PB than
those of any of the four GB variants tested.

\subsection{Computational cost of DynaPB}

In molecular dynamics, DynaPB stands in for the numerical PB calculation at every integration step, so we
compared the time of one evaluation of the polar solvation energy and forces with that of PB.
In Amber, molecular dynamics with numerical PB runs on CPUs in the sander program, which in AmberTools26
computes the PB energy and forces in a single process even in its parallel version, whereas the GPU
solver pbsa.cuda performs single-point calculations only\cite{Amber2026Manual}.
We therefore timed PB with serial sander on one core of an AMD EPYC 9554 processor, using the settings
of the PB-MD simulations above.
DynaPB was timed on 1 and 16 physical cores of the same processor and on one NVIDIA H100 NVL GPU, and
GBn2 in OpenMM on the same GPU, for the first conformation of each of the 14 test systems (Methods).
Over these systems (166 to 1,352 atoms), one evaluation took 1.36 to 32.4~s with PB and 0.125 to
0.223~ms with GBn2, and DynaPB took 0.61 to 26.1~s on one CPU core, 0.17 to 5.71~s on 16 CPU cores
and 7.98 to 53.6~ms on the GPU (Fig.~\ref{fig4}(a)).
For DynaPB, each time covers the PyTorch evaluation performed at every step of the DynaPB trajectories
above, including neighbor lists and transfers between CPU and GPU memory but not the molecular mechanics
terms. No time includes integration, so these are times per evaluation, not per step of molecular dynamics.

\begin{figure}[!tp]
\centering
\includegraphics[width=\textwidth]{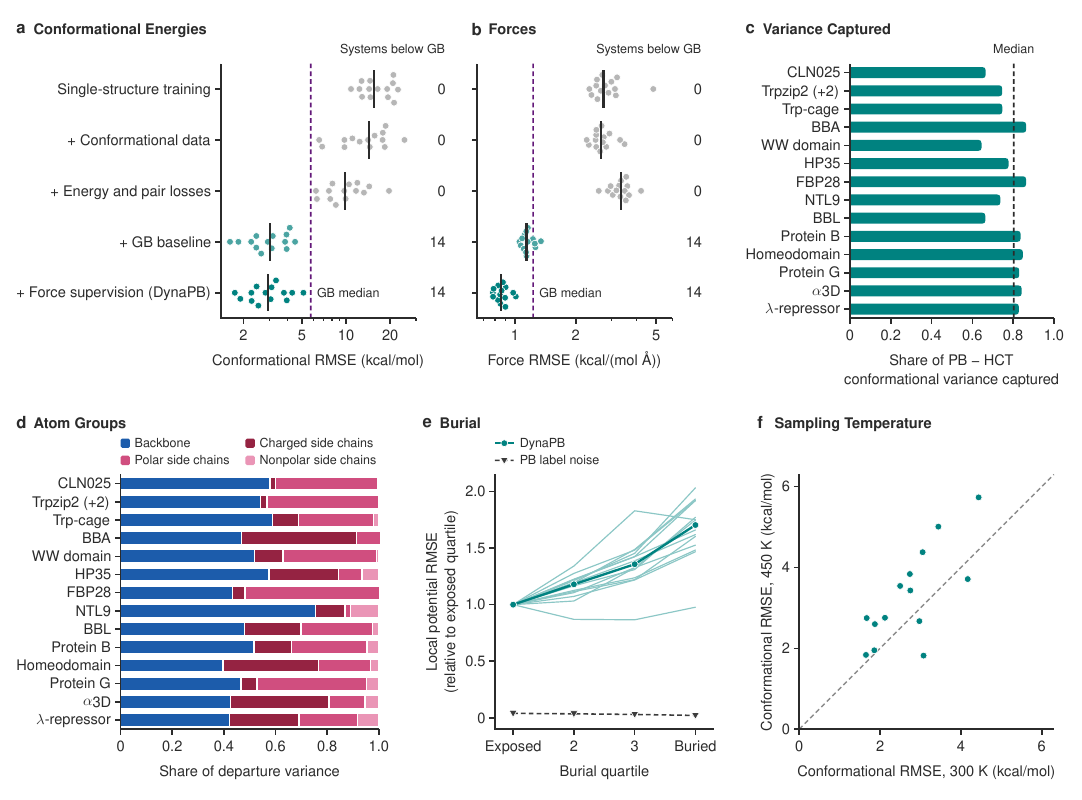}
\caption{Adding the GB baseline brings a transferable model closer to PB than GB, force supervision lowers its force RMSE, and DynaPB's remaining departures from PB are carried mostly by backbone and polar side-chain atoms. In (a) and (b), the five models are those of Table~\ref{tab1} from single-structure training to DynaPB: each adds one change to the model above it, and each was trained once. GB is the best of the 11 GB variants for each system and quantity, and PB labels are averages over five grid placements of each conformation. (c)--(f) show DynaPB on the 14 test systems, listed in order of size in (c) and (d). (a) Conformational RMSE of each model on the 14 test systems (dots; logarithmic axis); bars, medians; dashed line, median of GB (5.75~kcal/mol); right, number of systems on which the model's RMSE is below that of GB. (b) Force RMSE, as in (a); dashed line, median of GB (1.23~kcal/(mol\,\AA)). (c) Share of the conformational variance of PB $-$ HCT captured by DynaPB, one minus the squared ratio of the conformational RMSEs of DynaPB and HCT, where HCT (mbondi radii, solvent dielectric constant of PB) is the GB baseline of DynaPB; dashed line, median. (d) Covariance shares of four atom groups in the variance of DynaPB's departure from the PB energy over the 50 conformations of each system; the shares sum to one for each system, the backbone includes terminal and capping atoms, and two negative shares of nonpolar side chains, at most 0.009 in magnitude (BBA and FBP28), are not drawn. (e) RMSE of DynaPB's atomic reaction-field potentials from PB, after removing the mean departure over the atoms of each conformation, in quartiles of burial (number of other atoms within 10~\AA), relative to the most exposed quartile of each system; thin lines, the 14 systems; bold line, median; PB label noise (dashed line), the median over systems of the standard error of the five-placement mean of the PB potentials, on the same scale. (f) Conformational RMSE on the 25 conformations of each system sampled at 300~K and the 25 sampled at 450~K, with energies centered over all 50 conformations; dashed line, equal RMSE.}\label{fig5}
\end{figure}

Per system, the ratio of the PB time to the DynaPB time had a median of 1.05 on one CPU core, 4.33 on
16 CPU cores and 417 on the GPU, with ranges of 0.84 to 2.23, 3.37 to 8.82 and 136 to 604
(Fig.~\ref{fig4}(b)).
On 16 CPU cores and on the GPU, DynaPB took less time than PB for every system.
From 1 to 16 cores, the DynaPB time decreased by a median factor of 4.09 (range, 3.61 to 4.56).

Fig.~\ref{fig4}(c) sets these times against the conformational RMSE from PB. In this panel, the GB model
is GBn2 with its standard mbondi3 radii, the one timed in OpenMM on the same GPU; its median
conformational RMSE, 6.89~kcal/mol, is the sixth lowest of the 11 GB variants (6.18 to 8.71~kcal/mol)
and higher than that of GB, the best variant for each system (5.75~kcal/mol; Fig.~\ref{fig2}(b)).
The median conformational RMSE was 2.95~kcal/mol for DynaPB, and per system, the ratio of DynaPB to GBn2
had a median of 0.44 for the conformational RMSE and 147 for the time per evaluation on the GPU; on every
system, DynaPB's RMSE was lower and its time longer than those of GBn2.
Thus, on the GPU, DynaPB lay between GBn2 and serial numerical PB in evaluation time, with conformational
energies closer to PB than those of GBn2.

\subsection{Design choices and remaining departures from PB}

\begin{table}[!tp]
\centering
\caption{Single-structure and conformational accuracy of PBGNN, of the sequence of models leading to DynaPB and of two equivariant variants. Single-structure MAPE is the mean absolute percentage error of the polar solvation energies of 106 test proteins against PB recomputed with the PB settings of this work (Fig.~\ref{fig2}(b)). Conformational RMSE and force RMSE are medians over the 14 test systems, and the last two columns count the systems, of 14, on which a model's RMSE is below that of GB, the best of the 11 GB variants for each system and quantity. From single-structure training to DynaPB, each row adds one change to the row above (Methods); the two equivariant variants have the settings of + GB baseline and of DynaPB, respectively, with a PaiNN-style equivariant network\cite{Schutt2021PaiNN} in place of the continuous-filter network. Each model was trained once.}\label{tab1}
\footnotesize\setlength{\tabcolsep}{4pt}
\begin{tabular}{@{}lccccc@{}}
\toprule
 & Single-structure & Conformational & Force & \multicolumn{2}{c}{Systems below} \\
 & MAPE & RMSE & RMSE & \multicolumn{2}{c}{GB} \\
\cmidrule(l){5-6}
Model & (\%) & (kcal/mol) & (kcal/(mol\,\AA)) & Energy & Force \\
\midrule
PBGNN & 4.31 & 25.10 & 6.03 & 0 & 0 \\
\midrule
Single-structure training & 2.90 & 15.55 & 2.75 & 0 & 0 \\
+ Conformational data & 3.10 & 14.32 & 2.66 & 0 & 0 \\
+ Energy and pair losses & 2.65 & 9.83 & 3.34 & 0 & 0 \\
+ GB baseline & 0.47 & 3.02 & 1.14 & 14 & 14 \\
+ Force supervision (DynaPB) & 0.55 & 2.95 & 0.85 & 14 & 14 \\
\midrule
Equivariant, no force loss & 0.44 & 2.92 & 1.09 & 14 & 14 \\
Equivariant, force loss & 0.40 & 2.59 & 0.78 & 14 & 14 \\
\bottomrule
\end{tabular}
\end{table}

DynaPB differs from the model trained on single structures only (Table~\ref{tab1}) in four respects: conformations
from GB molecular dynamics in the training data, losses on energies and on energy differences between conformations,
the analytical GB baseline and force supervision. To see which of these bring a transferable model closer to PB than
GB, we added them one at a time, in this order, and trained each model once (Methods). Each change was
therefore assessed with the changes before it in place.
Adding the conformations, with atomic potentials still the only targets, lowered the median conformational RMSE from
15.55 to 14.32~kcal/mol (lower on 9 of the 14 test systems), and adding the two energy losses lowered it to
9.83~kcal/mol (lower on 12); neither model was below GB on any system (GB median, 5.75~kcal/mol; Fig.~\ref{fig5}(a) and
Table~\ref{tab1}).
Adding the GB baseline, with the same data and losses, lowered the RMSE on every system, to a median of
3.02~kcal/mol, below that of GB on all 14 systems.
Adding force supervision, which gives DynaPB, changed the median to 2.95~kcal/mol, with lower values on 6 of the 14
systems.

Force RMSE changed differently along the same sequence (Fig.~\ref{fig5}(b)). Without the GB baseline, its median was
2.75 and 2.66~kcal/(mol\,\AA) for the first two models and rose to 3.34~kcal/(mol\,\AA) with the two energy losses,
higher on all 14 systems.
With the GB baseline, the median was 1.14~kcal/(mol\,\AA), below GB on all 14 systems (GB median,
1.23~kcal/(mol\,\AA)), and force supervision lowered the force RMSE on every system, to a median of
0.85~kcal/(mol\,\AA).
With a PaiNN-style equivariant network\cite{Schutt2021PaiNN} in place of the continuous-filter network, force
supervision likewise lowered the force RMSE on every system, from a median of 1.09 to 0.78~kcal/(mol\,\AA), and the
equivariant model with force supervision had lower medians than DynaPB, 2.59 against 2.95~kcal/mol and 0.78 against
0.85~kcal/(mol\,\AA) (Table~\ref{tab1}).
The single-structure MAPE did not always change in the same direction as the conformational RMSE
(Table~\ref{tab1}): it rose from 2.90\% to 3.10\% with the conformations, fell to 2.65\% with the two energy losses
and to 0.47\% with the GB baseline, rose to 0.55\% with force supervision, and was 0.44\% and 0.40\% for the two
equivariant models.

DynaPB's analytical GB baseline is the HCT model\cite{Hawkins1996HCT} with mbondi radii, at the solvent dielectric
constant of the PB labels (Methods), so the network correction has to supply the part of PB that HCT does not
reproduce. Over the 50 conformations of each system, DynaPB captured a median of 0.80 of the variance of PB $-$ HCT,
from 0.65 for the WW domain to 0.86 for BBA (Fig.~\ref{fig5}(c)).
To locate the remainder, we divided the variance of DynaPB's departure from the PB energy over the 50 conformations,
the square of its conformational RMSE, into covariance shares of four atom groups that sum to one in each system
(Methods). Backbone atoms had a median share of 0.50, polar side chains 0.28, charged side chains 0.13 and nonpolar
side chains 0.03 (Fig.~\ref{fig5}(d)); the backbone share was the largest in 13 of the 14 systems, and the polar
side-chain share in FBP28.

Within each conformation, DynaPB's departures from the PB atomic potentials grew with burial, counted as the number of
atoms within 10~\AA{} of an atom (Fig.~\ref{fig5}(e)). After removing the mean departure over the atoms of each
conformation, the RMSE of the potentials in the most buried quartile of atoms was a median of 1.70 times that in the
most exposed quartile, and higher in 13 of the 14 systems.
The PB label noise, estimated from the scatter of the PB potentials over the five grid placements averaged in the
labels, was a median of 2.1\% of the exposed-quartile RMSE in the buried quartile and below 5\% in every quartile of
every system; this estimate does not include systematic error from the grid discretization.
Across conformations, DynaPB's conformational RMSE was larger on the 25 conformations sampled at 450~K than on the 25
sampled at 300~K for 11 of the 14 systems, all but BBA, FBP28 and Homeodomain (Fig.~\ref{fig5}(f)).
Thus, in this sequence of models, adding the GB baseline brought a transferable model closer to PB than GB on every
test system and force supervision lowered its force RMSE on every system, whereas DynaPB's remaining departures were
carried mostly by backbone and polar side-chain atoms and were larger for buried atoms; these analyses locate the
departures without identifying their cause.

\section{Discussion}\label{sec:discussion}

We asked whether PB solutions computed once could train a transferable model with energy-derived forces that is closer
to PB than GB, including on the conformations visited by its own dynamics. For the systems tested, they could: on 14
peptides and proteins outside the training data, DynaPB's conformational energy differences and forces were closer to
PB than those of each of 11 GB variants on every system, and on the conformations of seven MD trajectories, closer than
those of the four GB variants evaluated there.
Because GB was chosen afterwards for each system and quantity, using the PB labels, the comparison favors GB: no single
variant is the one chosen on every system.
The advantage did not extend to the smallest differences: for pairs of conformations whose PB energies differ by less
than 2~kcal/mol, DynaPB, GB and PBGNN ordered 50\% to 64\% of pairs as PB did, and for atoms with PB forces below
0.5~kcal/(mol\,\AA), the median force departure was 0.30~kcal/(mol\,\AA) for DynaPB and 0.28~kcal/(mol\,\AA) for GB.
Models trained on single structures were not closer to PB than GB on any system: PBGNN and the single-structure model had
lower single-structure MAPEs than most GB variants but higher conformational RMSEs than all of them. The energies of single structures, on which
learned PB models have mostly been assessed, are therefore not a sufficient test of a model meant for dynamics, which has
to be assessed on energy differences between conformations and on forces.

In the sequence of models leading to DynaPB, adding the analytical GB baseline was the change after which a transferable
model was closer to PB than GB on every test system; conformational data and energy losses lowered the conformational
RMSE without bringing any system below GB. This agrees with the reason for the baseline: GB already approximates the PB
reaction field from the same charges and radii, so the network has to learn only the departure of PB from HCT, and DynaPB
captured a median of 0.80 of the conformational variance of that departure.
Force supervision then lowered the force RMSE on every system with both networks of Table~\ref{tab1}; for DynaPB, it
changed the median conformational RMSE from 3.02 to 2.95~kcal/mol, with lower values on 6 of the 14 systems.
These attributions hold within this sequence only: the changes were added in one order, each model was trained once,
and no model combined the GB baseline with training on single structures alone.
The equivariant network with force supervision had lower medians than DynaPB in its single training run, 2.59 against
2.95~kcal/mol and 0.78 against 0.85~kcal/(mol\,\AA). DynaPB keeps the continuous-filter network of PBGNN, with which its
molecular dynamics, OpenMM export and timings were carried out; the equivariant variants, with 2.6 times as many
parameters, were evaluated on the test systems only, so their cost and behavior in dynamics remain to be measured.

DynaPB's remaining departures from PB were carried mostly by backbone and polar side-chain atoms and grew with burial,
whereas the noise of the PB labels from grid placement was a few percent of these departures. These analyses locate the
departures without identifying their cause, and they do not include the systematic discretization error of the PB grid,
which affects the reference itself.
DynaPB's conformational RMSE was larger on the conformations sampled at 450~K in 11 of the 14 systems, but this was not
specific to DynaPB: on the same conformations, the conformational RMSE of GB was larger at 450~K on all 14 systems, and
DynaPB's remained below GB's at both temperatures on every system (Supplementary Table~5).

All comparisons are with one PB model: the linear PB equation on a 0.35~\AA{} grid with mbondi radii, dielectric
constants of 1 and 80, zero ionic strength and no nonpolar term.
PB is the continuum reference that GB approximates, not explicit solvent, and some of GB's departures from it are
deliberate: in the mbondi3 radii used with GBn2, the radii of some arginine and carboxylate atoms were adjusted to
reproduce salt-bridge potentials of mean force in TIP3P water\cite{Nguyen2013GBneck2}, and in PB molecular dynamics of
peptides, salt bridges were less populated than in TIP3P\cite{Wang2010PBMD}. Being closer to PB than GB therefore need
not mean being closer to explicit solvent, particularly for salt bridges.
DynaPB supplies only the polar term, and the DynaPB simulations here included no nonpolar term. Its training data were
peptides and proteins with ff14SB charges and mbondi radii; other molecules, force fields or PB settings, such as a
nonzero ionic strength, would need new labels and training.

The molecular dynamics tests were short and few: one trajectory of 100 or 500~ps per system and condition, for four
systems of 166 to 304 atoms. They show energy conservation, Langevin runs of 500~ps that passed the stability checks and
closeness to PB on the conformations visited, but not equilibrium populations, which would require longer, replicated
simulations compared with PB-MD.
The test systems had 166 to 1,352 atoms; over this range, the ratio of DynaPB's to GB's conformational RMSE decreased
with size, but DynaPB's own RMSE rose from 1.75 to 5.13~kcal/mol, and larger proteins were not tested.
On one CPU core, a DynaPB evaluation took about as long as serial PB (median ratio 1.05); its speed advantage over PB
came from parallel hardware, a median of 4.33 times on 16 cores and 417 times on a GPU, on which it was a median of 147
times slower than GBn2. These times are per evaluation of the polar solvation energy and forces, not per MD step, and the
PB time depends on the PB settings.
Each model was trained once, so differences between models that are small or not consistent across systems are not
resolved.

These limits define the next tests: longer, replicated simulations compared with PB-MD, to see whether closeness to PB
along trajectories extends to conformational ensembles; larger proteins, to see how the departures and the cost grow; and
training data or inputs aimed at buried environments, where the local departures were largest. Because PB is solved only
to make training labels, the same procedure could be repeated for other PB settings at the cost of new labels and
training.
By moving the PB calculation from every integration step to a set of training labels computed once, DynaPB gives
implicit-solvent molecular dynamics polar solvation energies and forces closer to PB than those of any tested GB
variant, at a GPU cost between those of GB and numerical PB.

\section{Methods}\label{sec:methods}

\subsection{Model}\label{sec:methods:model}

For a molecule of $N$ atoms with coordinates $\mathbf r_i$, partial charges $q_i$ and intrinsic radii, DynaPB predicts
the atomic reaction-field potential $\phi_i$, the electrostatic potential at atom $i$ induced by the dielectric
solvent\cite{Roux1999Implicit}. The polar solvation energy and the atomic forces are
\begin{equation}
\Delta G_\mathrm{pol}=\frac{1}{2}\sum_{i=1}^{N}q_i\phi_i,\qquad
\mathbf F_i=-\frac{\partial\Delta G_\mathrm{pol}}{\partial\mathbf r_i},
\label{eq:methods:energy}
\end{equation}
with charges and radii held fixed; the forces are obtained by automatic differentiation in
PyTorch\cite{Paszke2019PyTorch}.
The potential is the sum of an analytical GB potential and a neural network term,
\begin{equation}
\begin{gathered}
\phi_i=\phi_i^\mathrm{GB}+\phi_i^\mathrm{NN},\qquad
\phi_i^\mathrm{GB}=-k_\mathrm{e}\Bigl(\frac{1}{\epsilon_\mathrm{in}}-\frac{1}{\epsilon_\mathrm{out}}\Bigr)
\sum_{j=1}^{N}\frac{q_j}{f_{ij}},\\
f_{ij}=\Bigl[r_{ij}^2+R_iR_j\exp\Bigl(-\frac{r_{ij}^2}{4R_iR_j}\Bigr)\Bigr]^{1/2},
\end{gathered}
\label{eq:methods:phi}
\end{equation}
so that $\frac12\sum_iq_i\phi_i^\mathrm{GB}$, self terms included, is the GB energy\cite{Still1990GB}. The effective
Born radii $R_i$ are those of the HCT model\cite{Hawkins1996HCT} as implemented in sander (\texttt{igb = 1}): pairwise
descreening with mbondi radii reduced by 0.09~\AA, the default screening factors of tleap and a 25~\AA{} limit on the
descreening sum. The dielectric constants are $\epsilon_\mathrm{in}=1$ and $\epsilon_\mathrm{out}=80$, those of the PB
labels, and $k_\mathrm{e}=332.05$~kcal\,\AA/(mol\,$e^2$). The GB term is computed in double precision and has no
trainable parameters; its coordinate derivatives, including those of the Born radii, enter the forces.

The network term uses the architecture of PBGNN\cite{Wu2025PBGNN}, a continuous-filter message-passing
network\cite{Schutt2018SchNet}, with a smooth cutoff (Supplementary Table~6). The input features of
each atom encode its charge only: the sines and cosines of $10^4q_i\,10^{-4k/63}$ ($k=0,\dots,63$), mapped to 128
features by a two-layer perceptron with a GELU activation. Interatomic distances are expanded in 128 Gaussian functions
with centers evenly spaced from 0 to 30~\AA{} and widths equal to their spacing. Five interaction blocks update the
features $\mathbf x_i$ as
\begin{equation}
\mathbf x_i\leftarrow\mathbf x_i+\mathbf g\Bigl(\sum_{j\neq i,\;r_{ij}<r_\mathrm{c}}c(r_{ij})\,
\mathbf W(r_{ij})\odot\mathbf A\mathbf x_j\Bigr),\qquad
c(r)=\frac{1}{2}\Bigl[1+\cos\Bigl(\frac{\pi r}{r_\mathrm{c}}\Bigr)\Bigr],
\label{eq:methods:block}
\end{equation}
where $\mathbf A$ is a linear map, $\mathbf W$ a two-layer filter network acting on the Gaussian expansion of $r_{ij}$
and $\mathbf g$ a two-layer update network, both with shifted-softplus activations, $\odot$ the elementwise product and
$r_\mathrm{c}=15$~\AA{} both the cutoff and the neighbor-list radius; $c$ and its first derivative vanish at
$r_\mathrm{c}$. A two-layer perceptron with a GELU activation maps the final features to $\phi_i^\mathrm{NN}$, in
kcal/(mol\,$e$). The network thus sees charges and distances only; elements and radii enter through the GB term. Its
461,825 parameters are shared by all atoms and molecules, and it is evaluated in single precision.

\subsection{Structures and conformations}\label{sec:methods:data}

Single protein structures were taken from the protein subset of SPACIER\cite{Wu2025SPACIER,Wu2025SPACIERData}, the data
set on which PBGNN was trained. Their PB energies and potentials were recomputed with the settings described below at
the coordinates supplied with the data set, after each topology had been rebuilt with tleap
(ff14SB\cite{Maier2015ff14SB}, mbondi radii) and its charges checked against the original ones to within $10^{-3}$~$e$;
526 structures were recomputed, and two could not be rebuilt. The partition of the data set was kept, with training
structures limited to 3,000 atoms: 370 training, 50 validation and 106 test structures, the test proteins having 268 to
5,566 atoms. Five training structures with a sequence identity of at least 0.9 to a test system (below) were removed,
leaving 365. On the 106 test proteins, the recomputed energies were on average 2.38\% more negative than the original
labels of the data set. Single-structure MAPE in this work is computed against the recomputed energies, which share the
PB settings of all other labels; values against the original labels are given in Supplementary
Table~7.

Conformations were sampled by GB molecular dynamics in OpenMM 8.6.1\cite{Eastman2024OpenMM8} with ff14SB, the GBn2
model\cite{Nguyen2013GBneck2} with mbondi3 radii (including OpenMM's default ACE nonpolar term), no cutoff, bonds to
hydrogen constrained and a Langevin middle integrator\cite{Zhang2019Middle} with a 2~fs time step and a friction
coefficient of 1~ps$^{-1}$, on the OpenCL platform in mixed precision. For each molecule and each of 300 and 450~K, a
run started from the energy-minimized structure (at most 500 iterations), was equilibrated for 50~ps and saved one
conformation every 10~ps. The conformation set comprises 6,340 conformations of 267 peptides and proteins of 205 to
1,491 atoms: 217 training proteins of the single-structure set with up to 1,500 atoms and a single unbroken chain (10
conformations at each temperature) and 50 additional peptides and small proteins of 13 to 60 residues from the Protein
Data Bank\cite{Berman2000PDB} (20 at each temperature; Supplementary Note~1). They were split by
molecule into 240 training molecules (5,720 conformations) and 27 validation molecules (620 conformations); 23 of the
validation molecules also contribute a single structure to the training set, so validation on conformations measures
held-out conformations rather than unseen molecules.

The 14 test systems are peptides and proteins of 166 to 1,352 atoms (Supplementary Table~8), built
with tleap from the first model of one chain of their Protein Data Bank entries, with hydrogens added by tleap in its
default protonation states and C-terminal amides retained. Fifty conformations of each, 25 at each temperature (700 in
total), were sampled with the same protocol. Training molecules with a sequence identity of at least 0.9 to any test
system were excluded from both training sets. Identity is the number of identical aligned positions in a Smith--Waterman
local alignment\cite{Smith1981Alignment} (match 2, mismatch $-1$, gap $-2$) divided by the length of the shorter
sequence, after removal of caps and nonstandard residues; the highest identity between a test system and a training
molecule was 0.515 (WW domain), and between a test system and a validation molecule 0.4.

\subsection{Numerical PB labels}\label{sec:methods:pb}

All PB labels were computed with AmberTools~26\cite{Case2023AmberTools} with one set of settings (Supplementary
Table~9): the linear finite-difference PB equation\cite{Luo2002PB,Wang2010PBSolvers} on a single grid of
0.35~\AA{} spacing with a fill ratio of 1.5, mbondi radii, solute and solvent dielectric constants of 1 and 80, zero
ionic strength, a 1.4~\AA{} probe radius, a convergence criterion of $10^{-6}$ and no nonpolar term. The polar solvation
energy is the difference between the electrostatic energies computed by pbsa with solvent dielectric constants of 80 and
1 (\texttt{eneopt = 1}, \texttt{cutnb = 99}), and the atomic reaction-field potentials are the difference between the
two potential maps at the atom positions; on the single structures, $\frac12\sum_iq_i\phi_i$ reproduced $\Delta
G_\mathrm{pol}$ to within $1.5\times10^{-4}$~kcal/mol. Polar solvation forces are the total forces from sander with
numerical PB (\texttt{ipb = 2}, \texttt{frcopt = 1}, otherwise the same settings) minus the vacuum forces at the same
coordinates (sander, \texttt{igb = 6}), so that the bonded and van der Waals terms cancel. Single structures have
potentials and energies; conformations also have forces.

To reduce the dependence of the test labels on the placement of the molecule on the grid\cite{Wang2012Grid}, each test
conformation was also labeled in four further placements, each a random rotation about the centroid followed by a
translation drawn uniformly between $-0.175$ and $0.175$~\AA{}, half a grid spacing, along each axis. Test energies and
potentials are means over the five placements, and forces were rotated back and averaged. For each atom, the
five-placement mean force was replaced by the mean of the four further placements when the force of the original
placement differed from that mean by more than 10~kcal/(mol\,\AA) (31 of the 471,450 atomic forces); these robust force
labels are used for all force comparisons on the test systems. The averaging reduces placement noise but not the
systematic discretization error at this grid spacing. Conformations from the molecular dynamics trajectories
(Fig.~\ref{fig3}) were labeled in a single placement with the same settings.

\subsection{GB comparisons}\label{sec:methods:gb}

GB energies and forces were computed with sander through its Python interface (AmberTools~26) for the HCT, OBC~I, OBC~II
and GBn2 models (\texttt{igb = 1}, 2, 5 and 8)\cite{Hawkins1996HCT,Onufriev2004OBC,Nguyen2013GBneck2}, each with mbondi,
mbondi2 and mbondi3 radii, except GBn2 with mbondi radii, which sander does not accept (mbondi contains 0.8~\AA{} radii,
and GBn2 accepts 1.0 to 2.0~\AA): 11 combinations, the GB variants. All used a solute dielectric constant of 1, sander's
default solvent dielectric constant of 78.5, no salt, no cutoff and a 25~\AA{} limit on the Born-radius sum. Energies
are the GB energy term, and forces are the total GB forces minus the vacuum forces. The radii recommended in Amber are
mbondi for HCT, mbondi2 for OBC~I and OBC~II and mbondi3 for GBn2\cite{Amber2026Manual}.
The conformational RMSE and force RMSE of every variant for each test system are given in Supplementary
Tables~10 and~11.

GB in the figures and tables is the GB variant closest to PB, chosen separately for each test system and quantity: the
variant with the lowest conformational RMSE for energies and the lowest force RMSE for forces, and for single
structures, the variant with the smallest absolute departure for each protein. This choice uses the PB labels of the
test data, and no single variant is the one chosen on all systems. On the trajectory conformations (Fig.~\ref{fig3}), GB
is the best, for each trajectory and quantity, of HCT, OBC~I and OBC~II with mbondi radii and GBn2 with mbondi3 radii,
the four variants computed for these conformations. In Fig.~\ref{fig4}(c), GBn2 with mbondi3 radii is compared alone; its
conformational RMSE is from sander and its time from OpenMM. The GB variants use $\epsilon_\mathrm{out}=78.5$ and the PB
labels 80, values whose factors $1-1/\epsilon_\mathrm{out}$ differ by 0.024\%.

\subsection{Training}\label{sec:methods:training}

The model was trained by minimizing
\begin{equation}
\begin{aligned}
\mathcal L&=\lambda_\phi\mathcal L_\phi+\lambda_E\mathcal L_E+\lambda_{\Delta E}\mathcal L_{\Delta E}
+\lambda_F\mathcal L_F,\\
\mathcal L_\phi&=\frac{1}{N_\mathcal{B}}\sum_{i}|q_i|\,\rho(\delta\phi_i),\qquad
\mathcal L_E=\Bigl\langle\rho\bigl(\delta E_s/\sqrt{N_s}\bigr)\Bigr\rangle_s,\\
\mathcal L_{\Delta E}&=\bigl\langle\rho(\delta E_s-\delta E_t)\bigr\rangle_{(s,t)},\qquad
\mathcal L_F=\bigl\langle\rho(\delta F_{i\alpha})\bigr\rangle_{i\alpha},
\end{aligned}
\label{eq:methods:loss}
\end{equation}
where $\delta$ denotes the departure of a predicted quantity from its PB label, the sum runs over the $N_\mathcal{B}$
atoms of a batch, $s$ over its structures and conformations of $N_s$ atoms, $(s,t)$ over its pairs of conformations of
one molecule and $i\alpha$ over the Cartesian components of its labeled atomic forces. The penalty $\rho$ is the smooth
L1 (Huber) function, $\rho(x)=x^2/2$ for $|x|<1$ and $|x|-1/2$ otherwise\cite{Huber1964Robust}, applied to values in
kcal/(mol\,$e$), kcal/mol and kcal/(mol\,\AA). The weights $\lambda_\phi$, $\lambda_E$, $\lambda_{\Delta E}$ and
$\lambda_F$ were 1, 0.5, 0.2 and 1, set before training and not tuned. Because the forces are derivatives of the energy,
the force loss trains the network through second derivatives, computed by automatic differentiation.

Each batch was built from up to four draws. A draw chose the single structures or the conformations with equal
probability, then a molecule uniformly, and took up to two distinct conformations of it (one for a single structure);
draws stopped when the next would have raised the batch above 8,000 atoms. Single structures have no force labels, and
their force terms were left out. To fit in GPU memory, each batch was processed in chunks of whole molecules of at most
3,000 atoms, with the losses weighted so that the accumulated gradient equals that of the whole batch, and activations
were recomputed during backpropagation\cite{Chen2016Checkpointing}.

Parameters were initialized at random and optimized with Adam\cite{Kingma2015Adam} without weight decay for 32,000
updates, with a cosine learning-rate schedule\cite{Loshchilov2017Cosine} from $5\times10^{-4}$ to $10^{-6}$ and
gradient-norm clipping\cite{Pascanu2013Clipping} at 10, in single precision with TF32 matrix multiplication on the GPU.
Every 2,000 updates, the model was evaluated on the validation sets, and the checkpoint with the lowest mean of the
validation single-structure MAPE (in \%) and the median validation conformational RMSE (in kcal/mol) was kept; for
DynaPB this was update 26,000. The test systems and test proteins were not used in training or checkpoint selection.
DynaPB and each model variant below were trained once, with random seed 0 for initialization and batch sampling.
Training DynaPB took 4.8~h on one NVIDIA H100 NVL GPU.

\subsection{Model variants}\label{sec:methods:variants}

The models of Table~\ref{tab1} and Fig.~\ref{fig5}(a,b) add one change at a time, in the order listed, and each was
trained once with seed 0; the network, optimizer and schedule are those of DynaPB. \textit{Single-structure training}
used the single structures only, the potential loss only, one structure per draw, at most 6,000 atoms per batch and no
GB term ($\phi_i=\phi_i^\mathrm{NN}$); without conformational validation data, its checkpoint was selected by the
validation single-structure MAPE alone. \textit{+ Conformational data} added the conformations, one per draw, with the
same loss and batch limit; from this model on, checkpoints were selected by the mean score described above, so this step
also changed the selection criterion. \textit{+ Energy and pair losses} added $\mathcal L_E$ and $\mathcal L_{\Delta E}$
and two conformations per draw, and raised the limit to 8,000 atoms per batch. \textit{+ GB baseline} added
$\phi^\mathrm{GB}$ with the same data and losses. \textit{+ Force supervision} added $\mathcal L_F$ and is DynaPB.

The two equivariant variants replace the five continuous-filter blocks by five PaiNN-style blocks\cite{Schutt2021PaiNN}
with 128 scalar and 128 vector features per atom and the same charge encoding, Gaussian expansion, cutoff, readout and
GB term (1,203,585 parameters). They were trained with the settings of \textit{+ GB baseline} and of DynaPB,
respectively; for the latter, the force loss was computed one conformation at a time to fit in memory, which leaves the
gradient unchanged.

PBGNN is the published model\cite{Wu2025PBGNN}, trained on the original labels of the single structures and evaluated as
published, with pair weights $c(r)$ of equation~\eqref{eq:methods:block} at $r_\mathrm{c}=30$~\AA{} set to zero beyond
the 15~\AA{} neighbor-list radius; its forces are the negative gradient of its energy.

\subsection{Accuracy measures}\label{sec:methods:metrics}

Single-structure MAPE is $100\%\times\frac1M\sum_m|E_m-E_m^\mathrm{PB}|/|E_m^\mathrm{PB}|$ over the $M=106$ test
proteins, against the recomputed PB energies. For the $K$ conformations of a test system, with $E_k$ and
$E_k^\mathrm{PB}$ the predicted and PB polar solvation energies of conformation $k$ and bars denoting means over the $K$
conformations,
\begin{equation}
\begin{gathered}
\mathrm{RMSE}_\mathrm{conf}=\Bigl\{\frac1K\sum_{k=1}^{K}\bigl[(E_k-\bar E)-(E^\mathrm{PB}_k-\bar E^\mathrm{PB})\bigr]^2
\Bigr\}^{1/2},\\
\mathrm{RMSE}_F=\Bigl\{\frac{1}{KN}\sum_{k=1}^{K}\sum_{i=1}^{N}\bigl|\mathbf F_{ik}-\mathbf F^\mathrm{PB}_{ik}\bigr|^2
\Bigr\}^{1/2},
\end{gathered}
\label{eq:methods:rmse}
\end{equation}
where the force RMSE uses the norm of the force-vector difference and is $\sqrt3$ times the RMSE of the force
components. On the test systems, $K=50$ and the force labels are the robust ones; on the trajectories, $K$ is the number
of saved conformations, and in Fig.~\ref{fig1}(d) the force RMSE is shown for each conformation ($K=1$). Summaries over
the 14 systems are medians, per-system ratios are summarized by their median and range, and counts give the number of
systems on which one RMSE is below another. Predictions were evaluated in single precision without TF32.

Energy differences between conformations ($\Delta\Delta G_\mathrm{pol}$) were compared on 400 pairs drawn at random
without replacement from the 1,225 pairs of each of CLN025, Trp-cage and $\lambda$-repressor (Fig.~\ref{fig2}(d), insets).
For pair ordering (Fig.~\ref{fig2}(f)), a pair is ordered as in PB when the model's energy difference has the sign of the
PB difference; all 1,225 pairs of each system (17,150 in total) were binned by $|\Delta\Delta
G_\mathrm{pol}^\mathrm{PB}|$ with edges at 1, 2, 5, 10, 20 and 50~kcal/mol. The size dependence of the per-system ratio
of DynaPB's to GB's conformational RMSE (Fig.~\ref{fig2}(e)) was fitted by ordinary least squares of the logarithm of the
ratio on the logarithm of the atom count; we report the slope with its standard error, $R^2$, the two-sided $P$ value of
the slope ($t$ test, 12 degrees of freedom) and the 95\% confidence band of the fitted mean. Atomic force departures
$|\Delta\mathbf F|=|\mathbf F-\mathbf F_\mathrm{PB}|$ were pooled over all atoms and conformations of the 14 systems
(471,450) and binned by the magnitude of the PB force with edges at 0.5, 1, 2, 4 and 8~kcal/(mol\,\AA).

\subsection{Analyses of the remaining departures}\label{sec:methods:departures}

For the captured variance (Fig.~\ref{fig5}(c)), with $C$ denoting centering over the 50 conformations of a system,
$r=C(E^\mathrm{PB}-E^\mathrm{HCT})$ and $\hat r=C(E^\mathrm{DynaPB}-E^\mathrm{HCT})$, the share of the PB~$-$~HCT
variance captured by DynaPB is
\begin{equation}
\eta=1-\frac{\sum_k(r_k-\hat r_k)^2}{\sum_kr_k^2}
=1-\Bigl(\frac{\mathrm{RMSE}_\mathrm{conf}^\mathrm{DynaPB}}{\mathrm{RMSE}_\mathrm{conf}^\mathrm{HCT}}\Bigr)^2,
\label{eq:methods:captured}
\end{equation}
where $E^\mathrm{HCT}$ is the sander HCT energy with mbondi radii ($\epsilon_\mathrm{out}=78.5$) multiplied by
$(1-1/80)/(1-1/78.5)$, the dielectric factor of DynaPB's GB term.

For the atom groups (Fig.~\ref{fig5}(d)), $\delta\phi_{ik}$ is the departure of DynaPB's potential at atom $i$ in
conformation $k$ from the five-placement PB potential, $c_{ik}=\frac12q_i\delta\phi_{ik}$ and $\delta E_k=\sum_ic_{ik}$.
The covariance share of atom group $g$ is
\begin{equation}
s_g=\frac{\mathrm{Cov}_k\bigl(\sum_{i\in g}c_{ik},\,\delta E_k\bigr)}{\mathrm{Var}_k(\delta E_k)},
\label{eq:methods:share}
\end{equation}
with the covariance and variance taken over the 50 conformations; $\mathrm{Var}_k(\delta E_k)$ is the square of the
conformational RMSE. The groups partition the atoms by residue and atom name: backbone (N, H, CA, HA, C and O, glycine
HA2 and HA3, terminal H1 to H3 and OXT, and capping groups), charged side chains (Asp, Glu, Lys, Arg and protonated
His), polar side chains (Ser, Thr, Asn, Gln, Tyr, neutral His, Cys and Trp) and nonpolar side chains (Ala, Val, Leu,
Ile, Met, Phe and Pro). The shares therefore sum to one; each includes covariances with the other groups and can be
negative.

Burial of an atom in a conformation is the number of other atoms within 10~\AA. The quartile edges are the minimum,
quartiles and maximum of burial over all atoms and conformations of a system, and each quartile includes both of its
edges, so atoms whose burial equals an inner edge are counted in both adjacent quartiles. The local potential RMSE of a
quartile (Fig.~\ref{fig5}(e)) is the RMS, over its atoms and all conformations, of $\delta\phi_{ik}$ minus the mean of
$\delta\phi_{jk}$ over all atoms $j$ of conformation $k$, given relative to the most exposed quartile of the system. For
the PB label noise, the potentials of each placement, each minus its mean over the atoms, were compared with their mean
over the five placements; the mean square of these deviations over the atoms of a quartile and all conformations,
multiplied by 5/4, estimates the variance of one placement, and its square root divided by $\sqrt5$ is the standard
error of the five-placement mean if placements are independent. It is given relative to DynaPB's local RMSE in the most
exposed quartile of the same system.

For the temperature comparison (Fig.~\ref{fig5}(f)), the energy departures $(E_k-\bar E)-(E_k^\mathrm{PB}-\bar
E^\mathrm{PB})$, centered over all 50 conformations, were split into the 25 conformations sampled at 300~K and the 25
sampled at 450~K, and the RMS was taken over each.

\subsection{Molecular dynamics}\label{sec:methods:md}

Simulations with DynaPB used OpenMM 8.6.1 with ff14SB (mbondi topologies), no nonbonded cutoff, no constraints and no
removal of center-of-mass motion, on one NVIDIA RTX A6000 GPU (OpenCL platform, mixed precision). The systems were
CLN025, Trp-cage and Trpzip2 (+2) from the test set and Trpzip2 (neutral), built from the same structure as Trpzip2 (+2)
with Lys8 and Lys12 neutral. DynaPB, the seed-0 model in single precision without TF32, was evaluated in PyTorch 2.8 on
the same GPU at every step. Its forces were applied through an OpenMM \texttt{CustomExternalForce} with energy
$-\sum_i\mathbf F_i\cdot\mathbf r_i$, whose per-atom parameters were set to the DynaPB forces at the current coordinates
before each step; the energy of this force was excluded and the DynaPB energy added to the potential energy.

Each run started with an L-BFGS energy minimization to a tolerance of 10~kJ/(mol\,nm), in five rounds of 100 iterations
with the force updated between rounds for DynaPB and in 500 iterations otherwise, and 10~ps of Langevin equilibration at
300~K (Langevin middle integrator, 1~fs time step, friction 1~ps$^{-1}$) with the same solvent model, after which the
center-of-mass velocity was set to zero once. NVE runs then used a Verlet integrator\cite{Verlet1967Dynamics} with a
0.25~fs time step for 100~ps, a short step chosen so that the drift mainly tests the consistency of forces and energy;
the total energy was recorded every 0.025~ps, and the drift is the least-squares slope of the total energy against time
divided by the number of atoms. Controls with ff14SB alone and with ff14SB and OpenMM GBn2 (mbondi3 radii) followed the
same protocol. Stability runs used the Langevin middle integrator at 300~K with a 1~fs time step and a friction of
1~ps$^{-1}$ for 500~ps, saving coordinates every 5~ps. Every 100 steps, a run was stopped if the coordinates or energy
were not finite, a bond length deviated from its force-field equilibrium value by more than 0.3~\AA, or the temperature,
from the kinetic energy with $3N$ degrees of freedom, exceeded 1.5 times the target. One trajectory was run for each
system and condition.

For use as a standard OpenMM force, the trained model with the charges, elements and radii of one molecule was compiled
to a TorchScript module that takes coordinates in nm, rebuilds the neighbor list and Born radii at every call and
returns the energy in kJ/mol; the TorchForce of OpenMM-Torch obtains the forces by automatic
differentiation\cite{Eastman2024OpenMM8}. This module was tested separately from the interface above, with OpenMM 8.5.2,
OpenMM-Torch 1.5.1 and PyTorch 2.12.1 (CUDA platform, mixed precision, network in single precision with TF32, NVIDIA RTX
A6000 GPU). At identical coordinates of eight test systems of 166 to 1,352 atoms, its energies differed from those of
the implementation above, also run with TF32, by at most $2.2\times10^{-5}$ in relative terms, and the RMS difference of
the force components was at most $4.2\times10^{-4}$~kcal/(mol\,\AA). In 20~ps NVE runs (0.25~fs, after 10~ps of
equilibration) of the four systems above, the drift ranged from $-1.32\times10^{-6}$ to
$+0.05\times10^{-6}$~kcal/(mol\,ps\,atom) (Supplementary Table~3).

Three 100~ps trajectories of CLN025, Trpzip2 (+2) and Trpzip2 (neutral) were run in sander (AmberTools~26) with
numerical PB forces (\texttt{ipb = 2}; the label settings except \texttt{eneopt = 2}, \texttt{frcopt = 2}, \texttt{cutnb
= 0} and the grid rebuilt at every step) and Langevin dynamics at 300~K (1~fs time step, friction 1~ps$^{-1}$, no
constraints), after 500 steps of minimization and 10~ps of Langevin equilibration with HCT (\texttt{igb = 1});
coordinates were saved every 1~ps.

The 101 conformations saved every 5~ps of each DynaPB stability run, including the start of production, and the 100 of
each PB-MD trajectory were labeled with single-placement PB with the label settings (\texttt{eneopt = 1}, \texttt{frcopt
= 1}) and with HCT, OBC~I and OBC~II (mbondi radii) and GBn2 (mbondi3 radii). Accuracy on these conformations is
therefore measured against the PB of the labels, not against the PB settings that generated the PB-MD trajectories.
Force RMSEs on the trajectories exclude the atomic forces at which the PB and GBn2/mbondi3 forces differ by more than
30~kcal/(mol\,\AA), 11 of 152,108, the same for every model; energies are not masked. At these forces, PB departs from
each of DynaPB, HCT and GBn2 by 28 to 356~kcal/(mol\,\AA), whereas the three agree with one another to within
8.4~kcal/(mol\,\AA); without the exclusion, DynaPB's force RMSE is also below that of GB on all seven trajectories. The
running RMS in Fig.~\ref{fig3}(c) is taken over 11 consecutive conformations (50~ps), centered and truncated at the ends.

\subsection{Computational cost}\label{sec:methods:cost}

Times are for one evaluation of the polar solvation energy and forces for the first conformation of each test system.
DynaPB was timed as the PyTorch evaluation used in the DynaPB trajectories: coordinates read from host memory, neighbor
list, GB term in double precision, network in single precision and forces by automatic differentiation, returned to host
memory, without activation recomputation, which the trajectory runs used and which does not change the result, and
without compilation; model loading, file input, molecular mechanics terms and integration are excluded. On the GPU, one
NVIDIA H100 NVL with TF32 disabled, the time is the median of 20 calls after three warm-up calls, with device
synchronization before and after each call. GBn2 was timed in OpenMM on the same GPU (OpenCL platform, mixed precision,
mbondi3 radii, default ACE term included) as the median of 100 evaluations of its force group alone after five warm-up
evaluations.

On CPUs, DynaPB ran on 1, 2, 4, 8 or 16 physical cores of one AMD EPYC 9554 processor, one NUMA node of a two-socket
node, with one thread per core and the second hardware thread of each core idle; the numerical-library and PyTorch
intra-op thread counts equaled the core count, with one inter-op thread, and each core count ran in its own pinned
process, in random order within a batch. Each of four batches made three warm-up and 20 timed calls per system, and the
time is the median of the four batch medians. PB was timed with serial sander, pinned to the first of these cores and
run with the settings of the PB-MD simulations: in each batch, half the difference between the force times reported by
sander for runs of three steps and one step, with a $10^{-9}$~ps time step, which excludes setup and output; the PB time
is the median over the four batches. Sander's force time includes the molecular mechanics terms, whose nonbonded part is
computed within its PB routine when \texttt{cutnb = 0}, and these were not separated, whereas the DynaPB and GBn2 times
exclude them. Time ratios were computed for each system and are summarized by their median and range over the 14
systems. Changing the number of threads changed DynaPB energies by less than $1.6\times10^{-7}$ in relative terms and
force components by less than $5.8\times10^{-6}$~kcal/(mol\,\AA).
Per-system times and ratios are listed in Supplementary Tables~12 and~13.

\bibliographystyle{sn-nature}
\bibliography{references}

\end{document}